\documentclass{article}

\usepackage{arxiv}

\usepackage[utf8]{inputenc}   
\usepackage[T1]{fontenc}      
\usepackage{hyperref}         
\usepackage{url}             
\usepackage{booktabs}        
\usepackage{amsfonts}        
\usepackage{amsmath}         
\usepackage{microtype}       
\usepackage{cleveref}        
\usepackage{graphicx}        
\graphicspath{{arxiv-style/}} 
\usepackage[numbers,sort&compress]{natbib} 
\usepackage{doi}
\usepackage{enumitem}
\setlist[itemize]{leftmargin=2em}
\setlist[enumerate]{leftmargin=2em}

\usepackage{color}

\newcommand{\abbrev}[1]{\textbf{#1}}

\title{Porting a Production CFD Code from Fortran to C++ \\Using a Self-Hosted LLM with Bitwise Validation}

\newif\ifuniqueAffiliation
\uniqueAffiliationtrue

\author{ \href{https://orcid.org/0000-0000-0000-0000}{\includegraphics[scale=0.06]{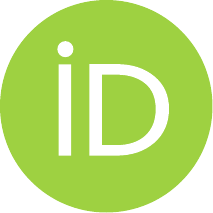}\hspace{1mm}Kengo~Suzuki}\\
	Academic Center for Computing and Media Studies\\
	Kyoto University\\
	Kyoto, Japan\\
	\texttt{suzuki@i.kyoto-u.ac.jp}\\
	\And
	Takeshi~Iwashita\\
	Academic Center for Computing and Media Studies\\
	Kyoto University\\Kyoto, Japan\\
	\And
	Kenya~Kitada\\
	Department of Mechanical Engineering and Science \\
	Kyoto University\\Kyoto, Japan \\
	\And
	Ryoichi~Kurose \\
	Department of Mechanical Engineering and Science \\
	Kyoto University\\Kyoto, Japan \\
}

\renewcommand{\shorttitle}{\textit{arXiv} -- Fortran-to-C++ Porting Using a Self-Hosted LLM}

\hypersetup{
  pdftitle={Porting a Production CFD Code from Fortran to C++ \\Using a Self-Hosted LLM with Bitwise Validation},
  pdfsubject={cs.SE, physics.comp-ph},
  pdfauthor={Kengo Suzuki},
  pdfkeywords={local LLM, self-hosted LLM, Fortran, C++, code translation, CFD, bit-exact},
}

\date{December 18, 2026}

\begin{document}
\maketitle

\begin{abstract}
We report a case study of porting a real-world computational fluid dynamics (\abbrev{CFD}) code with approximately 110,000 lines of Fortran to C++ using a self-hosted large language model (\abbrev{LLM}).
This work investigates two aspects of LLM-based code porting.
First, we examine whether a self-hosted LLM combined with a general-purpose coding agent can handle production-scale code porting.
Second, we explore a ``vibe coding''-like approach in which humans provide only instructions without directly writing, editing, or reviewing any code, including test scripts, during the porting process.
We used a self-hosted DeepSeek-family model with OpenCode and adopted bitwise identity of numerical outputs as the acceptance criterion.
The porting process took 18 active days and consumed approximately 7.2 billion tokens, including 7.0 billion cached tokens.
Independent validation after porting confirmed that the Fortran and C++ implementations produced bitwise-identical numerical outputs under the tested conditions, demonstrating the feasibility of both approaches.
However, stable operation of the self-hosted LLM and agent remained challenging, and the effectiveness of bitwise validation depended on the test conditions and the numerical outputs examined.
These findings suggest the importance of managing reliable agent execution and carefully selecting verification conditions.
\end{abstract}


\section{Introduction}
\label{sec:intro}

We report a case study on porting a real-world computational fluid dynamics (\abbrev{CFD}) code~\cite{kitada2025surface}, comprising approximately 110,000 lines of Fortran, to C++ using a self-hosted large language model (\abbrev{LLM}).
This work investigates the extent to which a self-hosted LLM combined with a general-purpose coding agent can port real-world simulation code.

In computational science, including CFD, many programs are written in Fortran.
Some of these are production software that have been developed and refined in research laboratories over several decades.
Through years of validation and enhancement, these programs embody not only established numerical methods but also specialized domain knowledge and implementation techniques.
They therefore form an important foundation for research and development.

Meanwhile, the growing adoption of accelerators, particularly graphics processing units (\abbrev{GPUs}), has increased the need to adapt existing Fortran programs to modern computing environments.
However, accelerator support in Fortran toolchains varies across computing platforms, while mature programming frameworks for performance portability such as Kokkos~\cite{trott2021kokkos} and RAJA~\cite{beckingsale2019raja} are available in C++.
Porting existing Fortran programs to C++ is therefore one possible step toward future accelerator support.

Nevertheless, manually porting production code containing tens of thousands of lines requires substantial effort.
This is particularly challenging for poorly documented research code that have grown increasingly complex through years of feature additions and modifications.
Re-implementing such programs while preserving the original numerical results is far from straightforward.

Recent advances in LLMs have opened up the possibility of automating such code translation tasks.
Beyond translation between programming languages, LLMs may also facilitate migration toward accelerator-compatible implementations~\cite{ren2026MigratingLegacy}.
However, many high-performance LLMs and coding agents are offered through commercial cloud services.
Research code may contain unpublished algorithms or proprietary technologies, making it difficult or impossible to submit them to external services due to confidentiality or compliance requirements.

Another practical challenge is that those responsible for porting may not fully understand the structure or implementation details of the original code.
For example, students who inherit an existing laboratory code may need to adapt it to a new computing environment without a thorough understanding of its internals.
They may also have limited experience with LLM-assisted software development.
In such situations, token-based API costs can become substantial when repeatedly analyzing and translating large programs.

Against this background, we investigate whether a real-world CFD code can be ported using a self-hosted LLM and an opensource coding agent, without direct human involvement in source-code editing or review.
Specifically, we address two research questions:
\begin{enumerate}
\item To what extent can a self-hosted, open-weight LLM port a production CFD code from Fortran to C++?
\item To what extent can such porting be performed through a ``vibe coding''-like approach, in which humans provide primarily high-level natural-language instructions without directly writing, editing, or reviewing source code?
\end{enumerate}

To investigate these questions, we conduct a case study using a gas--liquid two-phase CFD code based on the simplified marker and cell (\abbrev{SMAC}) method~\cite{kitada2025surface}.
Its Fortran source tree contains approximately 110,000 lines of code, including legacy implementations and unused code.
We use a DeepSeek-family LLM self-hosted on a single node of a supercomputer, together with the open-source coding agent platform OpenCode.

A distinguishing feature of this work is humans do not directly write, edit, or review source code during the porting process.
The LLM is responsible for code analysis, selection of routines ported, translation, test creation, error diagnosis, and corrections.
Human involvement is limited to providing high-level guidance, support for continued agent execution, and independent validation.
Even test code is not manually written by humans during the porting process.

To support this approach, we adopt bitwise identity between the numerical outputs of the original Fortran and ported C++ programs as the acceptance criterion.
Under a fixed toolchain and execution environment, bitwise identity across programming languages may be achievable by carefully preserving the order of floating-point operations.
This criterion allows the LLM to verify its translation results mechanically, without elaborate verification strategies.
We further distinguish between the results of the LLM's self-designed tests, independent verification, and subsequent corrections to assess both the capabilities and limitations of agent-driven porting.

The main contributions of this paper are threefold:
\begin{itemize}
\item \textbf{Exploring the feasibility of self-hosted LLM-based porting:}
We present a case study of porting a production-scale CFD code from Fortran to C++ using a self-hosted, open-weight LLM and a general-purpose coding agent, examining its practical capabilities and limitations.

\item \textbf{Evaluating bitwise identity as an acceptance criterion:}
We examine the effectiveness and limitations of bitwise identity in guiding LLM-driven translation and debugging, distinguishing between the results of LLM-generated tests and independent verification.

\item \textbf{Assessing porting without direct human code-level intervention:}
We investigate the extent to which code analysis, translation, testing, and debugging can be delegated to an LLM without human code editing or review, and identify situations in which human guidance remains necessary.
\end{itemize}

\section{Related Work}
\label{sec:related}

Recently, several studies have explored LLM-based translation of scientific programs, ranging from individual computational kernels to complete production programs.
These studies differ in their scale, translating objectives, degree of human involvement, validation criteria, and used LLMs.

\subsection{LLM-Based Porting of Scientific Codes}
Early studies on LLM-based Fortran-to-C/C++ translation primarily focused on individual code snippets and computational kernels, including Fortran2CPP~\cite{chen2024Fortran2CPPAutomating}, the work conducted by researchers at Los Alamos National Laboratory (LANL)~\cite{ranasinghe2025LLMAssistedTranslationa}, and CodeScribe~\cite{dhruv2025LeveragingLarge}.
Related studies have explored kernel translation and optimization to achieve performance portability~\cite{valero-lara2025LLMDrivenFortrantoC,gupta2026LegacyFortran}.
More recently, the focus has shifted toward the migration of entire scientific applications using agentic workflows.
Lahlou~et~al.~\cite{lahlou2026SystematicLLM} translated a land-surface model into differentiable JAX code, using module-level numerical validation.
Ren~et~al.~\cite{ren2026MigratingLegacy} ported the NICAM atmospheric model to C++/Kokkos.

The studies most closely related to ours are those on FESOM2~\cite{koldunov2026OceanModel} and NICAM~\cite{ren2026MigratingLegacy}.
Koldunov~et~al.\ ported approximately 74,000 lines of core Fortran code in the FESOM2 ocean model, first to C and subsequently to C++/Kokkos.
The Fortran-to-C port was validated by comparing long-term simulation statistics, while the C++/Kokkos implementation achieved bitwise agreement with the C reference implementation on CPUs.
Ren~et~al.\ used Claude Code with human review to port approximately 140,000 lines of Fortran code in the NICAM atmospheric model directly to C++/Kokkos, demonstrating statistical consistency with the original Fortran implementation through a 100-member ensemble comparison.

In contrast, our study investigates agent-driven porting using self-hosted LLMs without human code-level review.
We adopt bitwise agreement between the outputs of the original Fortran and ported C++ implementations as the validation criterion.

\subsection{Numerical Validation and Agent Autonomy}
Validation criteria in LLM-based code translation range from compilation success and code similarity to numerical agreement and statistical consistency.
For example, Fortran2CPP~\cite{chen2024Fortran2CPPAutomating} evaluates translation quality using CodeBLEU and compilation success rates, while the LANL study~\cite{ranasinghe2025LLMAssistedTranslationa} additionally evaluates the similarity of execution outputs between the original and translated programs.
At the application scale, the FESOM2 and NICAM studies validate their ports against the original Fortran implementations using long-term simulation statistics and ensemble comparisons, respectively~\cite{koldunov2026OceanModel,ren2026MigratingLegacy}.

Independent numerical validation is particularly important when increasing the autonomy of LLM agents.
Reddy~et~al.~\cite{reddy2026ArticulateWrong} demonstrated that LLMs can fail to identify semantic changes introduced during their own translations, highlighting the limitations of relying solely on LLM-based self-review.
In this work, we adopt bitwise identity of simulation outputs as an externally defined acceptance criterion to enable automated verification without human code-level review.
We also distinguish between tests designed by the LLM itself and independent verification to assess both the capabilities and limitations of agent-driven porting.

\subsection{Self-Hosted LLMs and CFD Automation}
The use of open-weight LLMs for HPC code translation and generation has been investigated~\cite{ranasinghe2025LLMAssistedTranslationa,gupta2026LegacyFortran,nader2026LLMHPC}.
In CFD, ChatCFD~\cite{fan2025ChatCFDLLMDriven} and OpenFOAMGPT~\cite{pandey2025OpenFOAMGPTretrievalaugmented,wang2025StatusQuo} have explored the use of open-weight LLMs to automate simulation setup and execution.
However, these CFD-specific studies primarily focus on automating simulation workflows rather than porting existing solvers while preserving their numerical behavior.

We employ a self-hosted open-weight LLM in conjunction with a general-purpose coding agent to port a production-scale CFD code.
Rather than developing a dedicated translation framework, we delegate code selection, translation, testing, and debugging to the agent.
By combining agent-driven porting with bitwise validation and independent verification, we investigate the feasibility and limitations of large-scale code porting with minimal human involvement at the code level.

\section{Approach}
\label{sec:approach}

This section describes the configuration of the self-hosted LLM and coding agent, followed by the porting strategy and verification procedure.

\subsection{LLM and Agent Environment}

We used the \texttt{DeepSeek-V4-Flash-0731} model\footnote{https://huggingface.co/deepseek-ai/DeepSeek-V4-Flash-0731}~\cite{deepseekai2026deepseekv4} with BF16-converted non-expert weights.
The model was configured to support a context window of up to one million tokens.
It was hosted using an inference server based on SGLang~0.5.16 on a GPU node of Kyoto University's supercomputer system, equipped with four NVIDIA A100 80GB SXM GPUs.
Because SGLang did not natively support this model on A100 GPUs, we applied a community patch for SGLang~0.5.16\footnote{https://github.com/yaleyoou/deepseek-v4-a100-sglang-v0516}.
We also cherry-picked selected commits from later SGLang versions to address known issues with \texttt{DeepSeek-V4-Flash-0731} inference.

We used a coding agent based on OpenCode~2.0.27, an open-source command-line tool for agentic coding.
The agent employed role-specific system prompts for the orchestrator, coder, explore, and reviewer roles, adapted and simplified from Oh My OpenAgent\footnote{https://github.com/code-yeongyu/oh-my-openagent}.
However, no system prompts specifically tailored to Fortran-to-C++ porting were provided.

The agent ran in a Lima/Apptainer container (Ubuntu~24.04) on a MacBook Air M4.
The compiler toolchain was fixed to GCC~13.3.0 and Open MPI~4.1.6, using \texttt{mpifort} with \texttt{gfortran} and \texttt{mpic++} with \texttt{g++} for Fortran and C++, respectively.
Since \texttt{gfortran} and \texttt{g++} share the GCC back end, it is possible for appropriately written Fortran and C++ implementations to produce identical machine instructions under the same target architecture and compatible compiler options.
However, sharing a back end does not guarantee identical instructions, as differences in language semantics, expression evaluation, and compiler transformations can affect the generated code.

We intentionally did not prescribe compiler options specifically aimed at producing identical machine instructions across Fortran and C++.
Instead, we instructed the agent to determine suitable settings for achieving bitwise identity.
The agent selected \texttt{-O1} as the optimization level for both languages and identified \texttt{-ffree-line-length-none}, \texttt{-fallow-argument-mismatch}, and \texttt{-std=legacy} as necessary options for compiling the Fortran code.

\subsection{Porting and Verification Workflow}

The target is a CFD code for gas--liquid two-phase flow based on the SMAC method.
The Fortran source tree contains approximately 110,000 lines of code, including code used in actual simulations, code under development, and unused legacy code.
In this study, the scope of porting was limited to routines reachable under a specific simulation configuration.
However, we passed the entire source tree to the LLM as-is, without any prior manual cleanup or reduction.
The LLM was therefore also responsible for identifying the files, modules, subroutines, and functions required for execution.
No human intervention was involved in identifying the active subset of the code or correcting the LLM's selection.
This approach reflects the fact that manually identifying and removing unnecessary code before porting can itself require substantial effort, particularly in research software.

The primary objective was to faithfully reproduce the numerical behavior of the original Fortran code rather than improve computational performance.
The ported code was also required to preserve the original functionality for writing physical quantities via MPI-IO for restarting simulations.
The LLM was instructed to use bitwise identity of these outputs between the Fortran and C++ implementations as the acceptance criterion.
This criterion is stricter than tolerance-based numerical comparisons, as it can detect even small computational differences if they are reflected in the outputs.
However, differences in internal computations that do not appear in the outputs cannot be detected, and the extent to which bitwise identity can be achieved depends on the execution conditions.
The effectiveness and limitations of this criterion are discussed in a later section.

The porting process was designed to delegate as much work as possible to the LLM.
A human provided high-level instructions in Japanese, while the agent handled code analysis, translation, building, testing, error analysis, and debugging.
Humans did not directly intervene in implementation details: they neither write, edit, nor review the Fortran, C++, or test source code.

The high-level instructions defined three stages that integrated code translation and numerical verification.

First, the agent was instructed to use the \texttt{ISO\_C\_BINDING} facility to establish an execution framework in which existing Fortran routines could be called from C++.
The agent then constructed a verification framework to check bitwise identity of the physical quantities written via MPI-IO.
Before replacing any Fortran routines, the agent confirmed bitwise identity between the original Fortran executable and the C++-driven executable that still called the original Fortran routines.

Next, the agent was instructed to incrementally replace Fortran routines with C++ implementations, using bitwise identity as the acceptance criterion throughout the process.
At this stage, the agent determined the units of porting, translation order, test conditions, and comparison procedures.
No specific translation rules were provided, even for well-known pitfalls in Fortran-to-C++ porting, such as differences in array memory layout and floating-point evaluation order.
Structural changes, such as splitting large routines into smaller functions, were permitted.
This stage was intended to assess how far the agent could progress by designing and conducting its own verification.

During this stage, human involvement was generally limited to maintaining continued agent operation.
When the agent stopped or requested guidance, the human typically followed its proposed course of action rather than specifying code modifications or numerical algorithm implementations.
In two cases, however, the human provided instructions on how the agent should proceed to address operational difficulties.
First, when continuous code generation became unstable for particularly large routines, the human provided abstract instructions to split them into functions of approximately 100 lines each.
Second, when OpenCode-specific problems arose, such as orphaned subagents, the human stopped the agent and instructed it to avoid the problematic behavior.

Finally, once the agent had completed the initial round of porting and reported the task as finished, the human instructed it to expand the verification conditions, including grid size, number of time steps, and number of processes.
The agent conducted these additional tests, diagnosed discrepancies, and corrected the code.
Even at this stage, humans did not directly edit or review the source code.

After these stages, a human independently verified the resulting code, separately from the agent's own tests.
By distinguishing among the results of the initial agent-driven porting, the subsequent expanded verification and corrections, and the final independent verification, this study evaluates the capabilities and limitations of LLM-driven code porting.

\section{Porting Results and Numerical Validation}
\label{sec:validation}

This section presents the recorded progress of the porting process and the results of numerical validation of the ported C++ code.

\subsection{Porting Progress and Workload}

\begin{figure}[tb]
\centering
\includegraphics[width=0.85\linewidth]{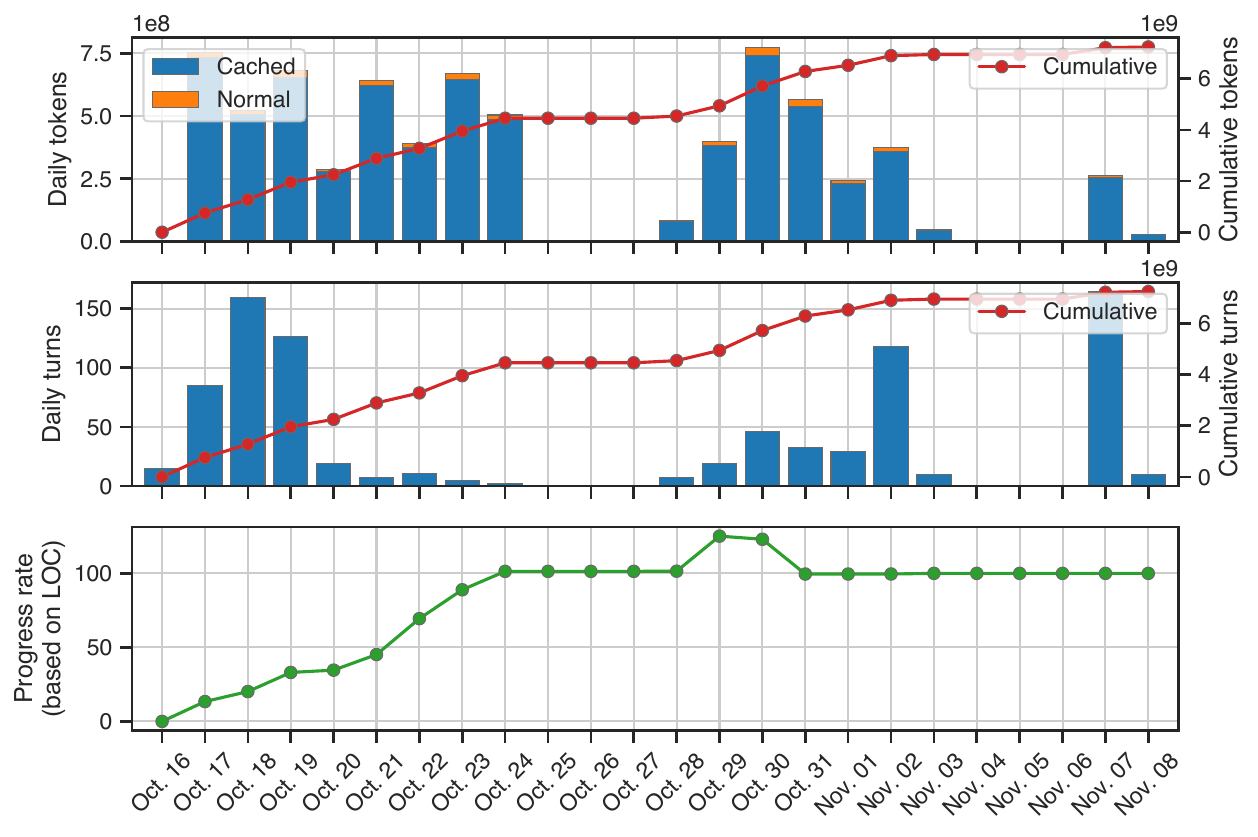}
\caption{Agent usage during the porting process.}
\label{fig:usage}
\end{figure}

\Cref{fig:usage} summarizes agent usage and porting progress.
The top panel shows token consumption, the middle panel shows the number of human instructions given to the agent, and the bottom panel provides a rough measure of porting progress based on the C++ line count relative to that of the final ported code.
The experiment consumed approximately 7.2 billion tokens, of which 7.0 billion were cached tokens.
A total of 865 human instructions to the agent were recorded.
These figures include activities related to environment setup, code translation, refactoring, testing, and debugging.

Specifically, the execution framework was established on October 16--18, 2026, and the agent was instructed to begin full-scale porting on October 19.
From then until October 28, porting progressed with little human intervention, primarily limited to prompting the agent to resume when it stopped.
On October 29--31, the agent was instructed to refactor the ported C++ code.
During this process, some duplicate C++ implementations were introduced, temporarily increasing the C++ line count beyond that of the final code and causing the reported progress rate to exceed 100\%.
On November 1--2, the agent was instructed to expand the verification conditions, and on November 7, additional issues identified during verification were addressed.

As shown in \cref{fig:usage}, human interaction was relatively frequent when new tasks were introduced, such as setting up the execution and verification environments on October 16--18 and expanding the verification conditions on November 1--2.
In contrast, during periods when the agent was actively translating code, few instructions were needed.
Although this observation is based on a single case study, it suggests that human involvement was concentrated on managing agent execution and defining verification tasks rather than on code translation itself.

\subsection{Validation Results}

In the initial stage, the agent independently selected the routines to be ported, determined the test conditions, and compared the results.
For validation, the agent selected a $16^3$ grid, 20 time steps, and 8 MPI processes.
Under these conditions, bitwise identity was achieved between the Fortran and C++ implementations.

After the agent reported completion of the initial porting task, the human instructed it to expand the verification conditions by varying the grid size, number of MPI processes, and number of time steps.
When the grid size and the number of processes unchanged, all physical quantities included in the validation remained bitwise identical between the Fortran and C++ implementations for up to 1,000 time steps, far beyond the 20 time steps initially tested by the agent.
However, further changes to the execution conditions revealed discrepancies.
For example, with a $32^3$ grid and 12 MPI processes, bitwise identity was lost after 25 time steps.
Thus, although the agent produced code that yielded bitwise-identical results even beyond its initial test conditions, the initial LLM-designed tests failed to detect all implementation errors.

The agent subsequently performed root-cause analysis and corrected the identified issues, which included:
\begin{itemize}
  \item Changes in floating-point evaluation order caused by unnecessary parentheses
  \item Incorrect array indexing
  \item A missing \texttt{break} statement in a \texttt{switch}/\texttt{case} construct
  \item Reversed operand order in a subtraction operation
  \item Missing halo communications
\end{itemize}
All identified issues were corrected by the agent without direct human code editing, following high-level instructions to expand the verification conditions.

Except for changes in floating-point evaluation order, these issues could potentially cause substantial numerical errors.
Notably, the reversed operand order in a subtraction operation fundamentally changed the computation but affected only extremely small values.
Under the initial test conditions set by the agent, this error did not appear in the compared outputs.
Even under expanded test conditions, it produced a difference of only approximately one unit in the last place after several tens of time steps.

Such a small discrepancy is difficult to distinguish from differences caused by floating-point evaluation order and could easily fall within the tolerance of conventional numerical comparisons.
By requiring bitwise identity, however, even this small discrepancy became subject to investigation and correction.
This case illustrates both the value of bitwise validation in detecting subtle implementation errors and the importance of selecting appropriate test conditions and quantities for comparison.

\subsection{Independent Validation}

Following these corrections, the resulting code was independently validated by a human.
Simulations performed on the AArch64 platform using various configurations (e.g., $16^3$, $32^3$, and $64^3$ grids with 8, 64, and 128 processes), each running for more than 10,000 time steps.
These simulations confirmed that the Fortran and C++ implementations produced bitwise-identical results for all physical quantities examined.

Validation was also performed on an x86\_64 platform.
On this platform, bitwise identity could not initially be achieved for the C++ implementation corresponding to Fortran's \texttt{MATMUL} intrinsic.
Investigation revealed that the reduction order used by the Fortran runtime's matrix multiplication routine differed between the AArch64 and x86\_64 platforms.
Although bitwise identity was obtained by directly calling the corresponding \texttt{libgfortran} routine (\texttt{\_gfortran\_matmul\_r8}) from C++, the agent was unable to reproduce its evaluation order in C++ within a practical time frame.

These results suggest that bitwise identity can be achieved for ordinary floating-point computations commonly found in scientific codes, whereas reproducing the behavior of library routines with multiple execution paths optimized for different hardware architectures or input conditions, such as matrix multiplication, can be considerably more challenging.
For such routines, a practical strategy may be to retain calls to the original Fortran implementation during the initial porting process and defer their replacement until the remaining code has been ported and validated.

\section{Discussion}
\label{sec:discussion}

\subsection{Failure Modes and Limitations}

In this work, we used a self-hosted LLM rather than a commercial cloud API, allowing us to process source code without sending it to external services and to use large numbers of tokens without API usage limits or per-token charges.
However, this approach introduced two practical challenges: inference speed and system stability.

First, inference speed could become a bottleneck.
On our A100-based system, the model generated approximately 93 tokens/s.
Although this speed was sufficient for autonomous code generation, waiting for LLM responses accounted for a substantial portion of the time spent on tasks requiring human interaction, such as test setup and debugging.
Measurements using the same model and inference engine on H100 and GH200 systems showed generation speeds approximately 1.5 times higher, suggesting that faster hardware could reduce the overall porting time.

Second, maintaining stable inference and agent execution required additional effort.
Unlike managed cloud APIs, a self-hosted LLM systems require users to manage these components themselves.
During the experiment, three major issues were observed.
\begin{itemize}
\item The inference server crashed several times during the porting process, despite the application of bug fixes from later versions of the inference server before the experiment. This indicates that the reliability of a self-hosted LLM system depends not only on the capabilities of the model itself but also on the stability of the inference server implementation.
\item Although configured to support a context window of up to one million tokens, the model sometimes exhibited unstable behavior when the context length reached approximately 250,000 tokens, requiring periodic context compaction to sustain long-running tasks.
\item Continuous file editing exceeding approximately 100 lines sometimes produced inconsistent output, requiring large routines to be divided into smaller units.
\end{itemize}

These observations are specific to the model and system configuration used in this study and may not generalize to other environments.
Nevertheless, they highlight a practical trade-off associated with self-hosting: while it enables extensive token usage without API-based limits, users must manage inference performance, server stability, and agent execution.
Improvements in these areas could reduce both the time required for porting and the need for human intervention.

\subsection{Human Involvement and Agent Autonomy}

In this study, the LLM performed code analysis, porting, testing, debugging, and corrections without humans directly editing or reviewing reviewing individual code modifications.
Human involvement was limited to defining objectives and acceptance criteria, providing high-level guidance, managing agent execution, and expanding verification conditions.

A key factor enabling this approach was the use of bitwise identity as an acceptance criterion, which allowed the LLM to verify numerical outputs against the original Fortran code without human-made tests or code-level review.
Initially, the LLM designed its own tests and achieved bitwise identity under limited conditions.
Independent verification revealed issues missed by these tests, but the subsequent root-cause analysis and corrections were still performed by the LLM.

These results suggest that clear acceptance criteria can reduce the need for human code editing and review, while human judgment remains important in defining verification conditions and evaluating the results.
Human intervention was also needed to maintain agent execution, although this did not require CFD- or Fortran-specific expertise.
Improved agent execution management could further reduce human involvement.

\subsection{Significance and Limitations of Bitwise Identity}

Bitwise identity was adopted as a strict acceptance criterion for automated validation.
Under a fixed GCC-based toolchain and execution environment, it enabled the detection and correction of porting errors, including differences in floating-point evaluation order.

However, achieving bitwise identity can require additional effort.
Mathematically equivalent transformations, such as replacing division with multiplication by a reciprocal, can produce different floating-point results and require additional corrections.
Thus, strict automated validation comes at the cost of additional porting effort.

Bitwise identity is also limited to the tested computational conditions and compared outputs.
It does not guarantee correctness for unexecuted code paths, untested configurations, or intermediate values that are not reflected in the outputs.
Moreover, its achievement depends on the compiler, libraries, and target architecture.
For example, on the x86\_64 platform, a C++ implementation of Fortran's \texttt{MATMUL} intrinsic failed to achieve bitwise identity, whereas calling the corresponding Fortran runtime routine succeeded.

Therefore, bitwise identity should be regarded as a strict acceptance criterion under specified conditions, rather than a general guarantee of correctness.
Although other criteria may be more appropriate for subsequent optimization, bitwise identity provides an effective means of automating verification and reducing human code-level involvement when the original code is available as a reference.

\subsection{Threats to Validity}

This study is a case study of a single CFD code.
The results demonstrate the feasibility of using a self-hosted LLM to port a production-scale codebase, but do not establish the general applicability of this approach to other Fortran codes.

First, the results depend on the LLM and agent configuration.
This study used a single DeepSeek-family model, a patched version of SGLang, and a specific OpenCode configuration.
Different models, inference engines, system prompts, or agent control mechanisms could affect porting success and the required level of human intervention.

Second, the characteristics of the target code may limit generalizability.
The active subset examined in this study made little use of lagacy Fortran features such as \texttt{EQUIVALENCE} and \texttt{COMMON}, which can complicate memory layout and data sharing.
Implementations that rely heavily on these features may require different porting strategies or additional verification.

Third, numerical validation was limited to specific compilers, execution environments, computational conditions, and selected outputs.
Correctness has not been established for unexecuted code paths or quantities outside the scope of validation.

Finally, the assessment of human involvement has limitations.
Although humans did not directly edit the source code, they defined the rough porting strategy, resumed interrupted tasks, expanded verification conditions, and performed final validation.
Therefore, this study does not demonstrate fully unattended code porting, but rather the feasibility of porting with reduced human involvement at the code level.

These limitations should be considered when applying the findings to other numerical simulation codes.

\section{Conclusions}
\label{sec:conclusions}

This paper presented a case study in which a production CFD code of approximately 110,000 lines was ported from Fortran to C++ using an open-weight LLM self-hosted on an on-premise computer.
The porting process was conducted without direct human editing or review of individual source-code modifications.

The LLM initially achieved bitwise identity between the Fortran and C++ implementation under its self-designed test conditions.
Although human-instructed verification revealed discrepancies under additional conditions, the LLM identified and corrected the underlying issues.
Subsequent independent validation on the AArch64 platform confirmed bitwise identity for all examined physical quantities in simulations exceeding 10,000 time steps.

These results demonstrate the feasibility of using a self-hosted LLM to port production-scale CFD code without direct human code editing or review of individual modifications.
Bitwise identity provided a strict acceptance criterion that enabled the LLM to validate and correct its own modifications against the original Fortran implementation.
However, human involvement remained necessary to define and expand verification conditions, evaluate the results, and manage agent execution.
Thus, the study demonstrates the feasibility of a ``vibe coding''-like approach with limited human involvement at the code level, rather than fully unattended porting.

Several limitations remain.
Maintaining stable inference and agent execution required additional effort, particularly when handling long contexts and large code-generation tasks.
Moreover, bitwise identity was established only for the tested configurations and outputs under specific toolchain and execution environments, and does not guarantee correctness in untested conditions.
The failure of the LLM's initial tests to detect all implementation errors further highlights the importance of human judgment in verification.

Future work will investigate the use of smaller LLMs, extend the approach to codes using legacy Fortran features and modern Fortran constructs, and explore improved agent execution frameworks to enhance stability and reduce porting time.

\section*{Acknowledgment}
The authors thank OpenAI's ChatGPT (GPT-6) for assistance with language editing and critical and constructive feedback on successive drafts.
All technical details, analyses, and conclusions were reviewed and approved by the authors, who take full responsibility for the content of this work.

\bibliographystyle{unsrtnat}
\bibliography{f2c}

@misc{chen2024Fortran2CPPAutomating,
  title = {{{Fortran2CPP}}: {{Automating Fortran}}-to-{{C}}++ {{Translation}} Using {{LLMs}} via {{Multi-Turn Dialogue}} and {{Dual-Agent Integration}}},
  author = {Chen, Le and Lei, Bin and Zhou, Dunzhi and Lin, Pei-Hung and Liao, Chunhua and Ding, Caiwen and Jannesari, Ali},
  year = 2024,
  number = {arXiv:2412.19770},
  eprint = {2412.19770},
  publisher = {arXiv},
  doi = {10.48550/ARXIV.2412.19770},
  archiveprefix = {arXiv}
}

@inproceedings{dhruv2025LeveragingLarge,
  title = {Leveraging {{Large Language Models}} for {{Code Translation}} and {{Software Development}} in {{Scientific Computing}}},
  booktitle = {Proceedings of the {{Platform}} for {{Advanced Scientific Computing Conference}}},
  author = {Dhruv, Akash and Dubey, Anshu},
  year = 2025,
  month = jun,
  pages = {1--9},
  publisher = {ACM},
  address = {FHNW University of Applied Sciences and Arts Northwestern Switzerland Brugg-Windisch Switzerland},
  doi = {10.1145/3732775.3733572},
  langid = {english}
}

@misc{fan2025ChatCFDLLMDriven,
  title = {{{ChatCFD}}: {{An LLM-Driven Agent}} for {{End}}-to-{{End CFD Automation}} with {{Structured Knowledge}} and {{Reasoning}}},
  author = {Fan, E and Hu, Kang and Wu, Zhuowen and Ge, Jiangyang and Miao, Jiawei and Zhang, Yuzhi and Sun, He and Wang, Weizong and Zhang, Tianhan},
  year = 2025,
  number = {arXiv:2506.02019},
  eprint = {2506.02019},
  publisher = {arXiv},
  doi = {10.48550/ARXIV.2506.02019},
  archiveprefix = {arXiv}
}

@article{gupta2026LegacyFortran,
  title = {From {{Legacy Fortran}} to {{Portable Kokkos}}: {{An Autonomous Agentic AI Workflow}}},
  shorttitle = {From {{Legacy Fortran}} to {{Portable Kokkos}}},
  author = {Gupta, Sparsh and Kamalakkannan, Kamalavasan and Moraru, Maxim and Shipman, Galen and Diehl, Patrick},
  year = 2026,
  journal = {IEEE Transactions on Software Engineering},
  pages = {1--12},
  doi = {10.1109/TSE.2026.3752617},
  copyright = {https://ieeexplore.ieee.org/Xplorehelp/downloads/license-information/IEEE.html}
}

@misc{koldunov2026OceanModel,
  title = {An {{Ocean Model Ported}} by a {{Large Language Model}}: {{Experience}} and {{Lessons}} from {{FESOM2}} ({{Fortran}} to {{C}} to {{C}}++/{{Kokkos}})},
  author = {Koldunov, Nikolay V. and Cheedela, Suvarchal K. and Danilov, Sergey and Sidorenko, Dmitry and Beyer, Sebastian and Jung, Thomas},
  year = 2026,
  number = {arXiv:2606.11356},
  eprint = {2606.11356},
  publisher = {arXiv},
  doi = {10.48550/ARXIV.2606.11356},
  archiveprefix = {arXiv}
}

@misc{lahlou2026SystematicLLM,
  title = {Systematic {{LLM Translation}} of {{Legacy Scientific Code}} to {{Differentiable Frameworks}}: {{Application}} to a {{Land Surface Model}}},
  author = {Lahlou, Aya and Hawkins, Linnia and Gentine, Pierre},
  year = 2026,
  number = {arXiv:2606.07681},
  eprint = {2606.07681},
  publisher = {arXiv},
  doi = {10.48550/ARXIV.2606.07681},
  archiveprefix = {arXiv}
}

@incollection{nader2026LLMHPC,
  title = {{{LLM}} \& {{HPC}}: {{Benchmarking DeepSeek}}'s {{Performance}} in {{High-Performance Computing Tasks}}},
  shorttitle = {{{LLM}} \& {{HPC}}},
  booktitle = {High {{Performance Computing}}},
  author = {Nader, Noujoud and Diehl, Patrick and Brandt, Steve and Kaiser, Hartmut},
  editor = {Neuwirth, Sarah and Paul, Arnab Kumar and Weinzierl, Tobias and Carson, Erin Claire},
  year = 2026,
  series = {Lecture {{Notes}} in {{Computer Science}}},
  volume = {16091},
  pages = {626--638},
  publisher = {Springer Nature Switzerland},
  address = {Cham},
  doi = {10.1007/978-3-032-07612-0_48},
  langid = {english}
}

@article{pandey2025OpenFOAMGPTretrievalaugmented,
  title = {{{OpenFOAMGPT}}: {{A}} Retrieval-Augmented Large Language Model ({{LLM}}) Agent for {{OpenFOAM}}-Based Computational Fluid Dynamics},
  shorttitle = {{{OpenFOAMGPT}}},
  author = {Pandey, Sandeep and Xu, Ran and Wang, Wenkang and Chu, Xu},
  year = 2025,
  month = mar,
  journal = {Physics of Fluids},
  volume = {37},
  number = {3},
  pages = {035120},
  doi = {10.1063/5.0257555},
  langid = {english}
}

@inproceedings{ranasinghe2025LLMAssistedTranslationa,
  title = {{{LLM-Assisted Translation}} of {{Legacy FORTRAN Codes}} to {{C}}++: {{A Cross-Platform Study}}},
  shorttitle = {{{LLM-Assisted Translation}} of {{Legacy FORTRAN Codes}} to {{C}}++},
  booktitle = {Proceedings of the 1st {{Workshop}} on {{AI}} and {{Scientific Discovery}}: {{Directions}} and {{Opportunities}}},
  author = {Ranasinghe, Nishath Rajiv and Jones, Shawn M. and Kucer, Michal and Biswas, Ayan and O'Malley, Daniel and Most, Alexander and Wanna, Selma Liliane and Sreekumar, Ajay},
  year = 2025,
  pages = {58--69},
  publisher = {Association for Computational Linguistics},
  address = {Albuquerque, New Mexico, USA},
  doi = {10.18653/v1/2025.aisd-main.6},
  langid = {english}
}

@misc{reddy2026ArticulateWrong,
  title = {Articulate but {{Wrong}}: {{Self-Review Failures}} in {{LLM-Based Code Modernization}}},
  author = {Reddy, Gokul Chandra Purnachandra and Lolla, Aditya and Sanku, Harsha},
  year = 2026,
  number = {arXiv:2605.21537},
  eprint = {2605.21537},
  publisher = {arXiv},
  doi = {10.48550/ARXIV.2605.21537},
  archiveprefix = {arXiv}
}

@misc{ren2026MigratingLegacy,
  title = {Migrating a {{Legacy Scientific Application}} with an {{AI Coding Agent}}: {{NICAM}} from {{Fortran}} to {{Kokkos}}},
  author = {Ren, Xuanzhengbo and Shimokawabe, Takashi and Yashiro, Hisashi},
  year = 2026,
  number = {arXiv:2610.41313},
  eprint = {2610.41313},
  publisher = {arXiv},
  doi = {10.48550/ARXIV.2610.41313},
  archiveprefix = {arXiv}
}

@inproceedings{valero-lara2025LLMDrivenFortrantoC,
  title = {{{LLM-Driven Fortran}}-to-{{C}}/{{C}}++ {{Portability}} for {{Parallel Scientific Codes}}},
  booktitle = {2025 {{IEEE International Conference}} on {{eScience}} ({{eScience}})},
  author = {{Valero-Lara}, Pedro and Godoy, William F. and Gonzalez, Jose and Huante, Alexis and {Gauthier-Chaparro}, Hallyma and Gonzalez, Jhonny and Tang, Yuguo Kelly and Teranishi, Keita and Vetter, Jeffrey S.},
  year = 2025,
  month = sep,
  pages = {385--394},
  publisher = {IEEE},
  doi = {10.1109/escience65000.2025.00083},
  copyright = {https://doi.org/10.15223/policy-029, https://doi.org/10.15223/policy-037}
}

@misc{wang2025StatusQuo,
  title = {A {{Status Quo Investigation}} of {{Large Language Models}} towards {{Cost-Effective CFD Automation}} with {{OpenFOAMGPT}}: {{ChatGPT}} vs. {{Qwen}} vs. {{Deepseek}}},
  author = {Wang, Wenkang and Xu, Ran and Feng, Jingsen and Zhang, Qingfu and Chu, Xu},
  year = 2025,
  number = {arXiv:2504.02888},
  eprint = {2504.02888},
  publisher = {arXiv},
  doi = {10.48550/ARXIV.2504.02888},
  archiveprefix = {arXiv}
}

@article{kitada2025surface,
  title={Surface wettability effect on atomization and evaporation of wall-impinging liquid fuel jets in crossflow},
  author={Kitada, K and Wei, T and Iwashita, T and Kurose, R},
  journal={Physics of Fluids},
  volume={37},
  number={3},
  year={2025},
  publisher={AIP Publishing}
}

@article{trott2021kokkos,
  title={The kokkos ecosystem: Comprehensive performance portability for high performance computing},
  author={Trott, Christian and Berger-Vergiat, Luc and Poliakoff, David and Rajamanickam, Sivasankaran and Lebrun-Grandie, Damien and Madsen, Jonathan and Al Awar, Nader and Gligoric, Milos and Shipman, Galen and Womeldorff, Geoff},
  journal={Computing in Science \& Engineering},
  volume={23},
  number={5},
  pages={10--18},
  year={2021},
  publisher={IEEE}
}

@inproceedings{beckingsale2019raja,
  title={RAJA: Portable performance for large-scale scientific applications},
  author={Beckingsale, David A and Burmark, Jason and Hornung, Rich and Jones, Holger and Killian, William and Kunen, Adam J and Pearce, Olga and Robinson, Peter and Ryujin, Brian S and Scogland, Thomas RW},
  booktitle={2019 ieee/acm international workshop on performance, portability and productivity in hpc (p3hpc)},
  pages={71--81},
  year={2019},
  organization={IEEE}
}

@misc{deepseekai2026deepseekv4,
      title={{DeepSeek-V4: Towards Highly Efficient Million-Token Context Intelligence}},
      author={DeepSeek-AI},
      year={2026},
}

\end{document}